\documentclass[aps,prl,reprint,superscriptaddress]{revtex4-2}

\usepackage[T1]{fontenc}
\usepackage{xr-hyper}
\usepackage[colorlinks=true, linkcolor=blue, citecolor=blue]{hyperref}
\usepackage{amsmath,amssymb,amsfonts,latexsym}
\usepackage{dsfont}
\usepackage{bm} % bold symbols in math mode
\usepackage[mathcal]{euscript}
\usepackage{array}
\usepackage{multirow}
\usepackage{graphicx}
\usepackage{color}
\usepackage{psfrag}
\usepackage[caption = false]{subfig}

\newcommand{\gul}{Gulliver UMR CNRS 7083, ESPCI Paris, PSL Research University, 10 rue Vauquelin, 75005 Paris, France}
\newcommand{\isir}{Institut des Systèmes Intelligents et de Robotique, Sorbonne Universit\'{e}, CNRS, ISIR, F-75005 Paris, France}
\newcommand{\su}{Laboratoire Jean Perrin, IBPS,  Sorbonne Universit\'{e}, CNRS, F-75005 Paris, France}

\newcommand{\beq}{\begin{equation}}
\newcommand{\eeq}{\end{equation}}
\newcommand{\ben}{\begin{equation*}}
\newcommand{\een}{\end{equation*}}
\newcommand{\bseq}{\begin{subequations}}
\newcommand{\eseq}{\end{subequations}}
\newcommand{\bea}{\begin{eqnarray}}
\newcommand{\eea}{\end{eqnarray}}
\newcommand{\bal}{\begin{align}}
\newcommand{\eal}{\end{align}}

\newcommand{\mbar}{\bar m}
\newcommand{\lL}{\tilde\lambda_T}

\newcommand{\lT}{\tilde{\lambda}_{T}}

\newcommand{\Db}{\bar D}

\newcommand{\conv}{\mathbin{*}}

\begin{document}
%\graphicspath{{./Figures/}}

%\title{Collective Learning Without Direct Sensorimotor Coupling Induces Localization at the Edges of Favorable Regions \\{\it or}\\ Collective Learning as a Mechanism for Spatial Information Processing Beyond the Capabilities of Individual Policies}

\title{Learning-induced collective response of individually non-responsive agents}

\author{Azadeh Malekhan}
\thanks{These authors contributed equally to this work.}
\affiliation{\gul}
\author{Gerhard Jung}
\thanks{These authors contributed equally to this work.}
\affiliation{Universit\'e Grenoble Alpes, CNRS, LIPhy, 38000 Grenoble, France}
\affiliation{Institut f\"ur Theoretische Physik, Universit\"at Innsbruck, 6020 Innsbruck, Austria}
\author{Keivan Amini}
\thanks{These authors contributed equally to this work.}
\affiliation{\gul}\affiliation{\isir}
\author{Nicolas Bredeche}
\affiliation{\isir}
\affiliation{\su}
\author{Eric Bertin}
\affiliation{Universit\'e Grenoble Alpes, CNRS, LIPhy, 38000 Grenoble, France}
\author{Olivier Dauchot} 
\affiliation{\gul}

\begin{abstract}
How can a population respond to its environment when none of its members can directly control its dynamics in response to the environment? Here agents, with environment-independent motility, explore their environment stochastically, accumulate a reward based on past environmental exposure, and exchange motility parameters, or policies, through local, reward-based interactions. We show that such collective learning induces spontaneous real-space aggregation, localized on the rewarding side of the edge of rewarding areas. We demonstrate this phenomenon experimentally in swarms of run-and-tumble robots, and reproduce it in simulations of active Brownian particles and purely diffusive agents. 
We also report that diffusion in the policy space is necessary to sustain this non-equilibrium localized steady state.
A kinetic theory and an analytically tractable hydrodynamic reduction reveal how differential exploration generates spatial contrasts between fast and slow policies in the accumulated reward, which local policy selection converts into an emergent, environment-dependent transport response. Our results establish collective learning as a mechanism for spatial information processing and localization beyond the capabilities of individual motion policies.
\end{abstract}

\maketitle
The ability to navigate heterogeneous environments is commonly associated with sensorimotor control, whereby organisms or robots respond to environmental cues ~\cite{wadhams2004,wilde2017}. Photokinesis results from a dependence of motility on local illumination~\cite{wilde2017} while bacterial chemotaxis is based on modulation of tumbling statistics in response to temporal changes in chemical concentration~\cite{wadhams2004}. Environmental responses do not necessarily require individual gradient sensing. Chemotaxis can arise from spatially varying diffusivity controlled by the local environment~\cite{yoon2015}, or emerge collectively in groups of cells that sense local concentrations but cannot navigate gradients individually~\cite{camley2016}.

These responsive behaviors can result from optimal control~\cite{floyd2024learning,cocconi2024dissipation,han2025fluctuation} or some form of adaptation or reinforcement learning~\cite{durve2020learning,monderkamp2022active,boccardo2024reinforcement,munoz2026emergent}. The latter can be used to design individual navigation strategies~\cite{nava2018markovian,liebchen2019optimal,piro2021optimal,piro2022optimal,piro2022efficiency,nasiri2023optimal,mukhopadhyay2026automated,olsen2026information,bilai2026theory} and control collective organization in active matter~\cite{falk2021,gerhard2021,loeffler2023}. An alternative route consists of decentralized collective learning, where agents exchange and select behavioral parameters, also called policies, through local interactions, based on their accumulated performance~\cite{bredeche2018embodied, bredeche2021social, ben2023morphological, kuckling2023, cazenille2025signalling}. 
%£
In all cases, the environment directly regulates some aspect of individual motion. In contrast, there exist examples of bacteria colonies that encode the environmental response solely via evolutionary dynamics \cite{mookherjee2023phenotypic}. This raises a more fundamental question: can collective learning generate an environmental response that none of the available individual policies can produce?

Here, we answer this question positively. We consider populations of agents whose individual motility is independent of the environment. Each agent follows a stochastic dynamics characterized by a fixed motility, evaluates its reward as the accumulated exposure to a spatially heterogeneous light field, and copies the motility policy of more successful neighbors upon encounter. Although all individual policies are equivalent up to a rescaling of time, and no individual policy can produce preferential localization in the illuminated region, collective learning generates a pronounced accumulation at the illuminated side of the light--dark interface. 
In the absence of diffusion in the policy space, also called mutations, the system eventually reaches policy consensus, and localization disappears. Mutations sustain behavioral diversity, which in turn stabilizes the non-equilibrium localized steady state, with slow agents accumulating at the interface and fast agents remaining evenly distributed.
\begin{figure}[t!]
\centering
\includegraphics[width=0.95\linewidth]{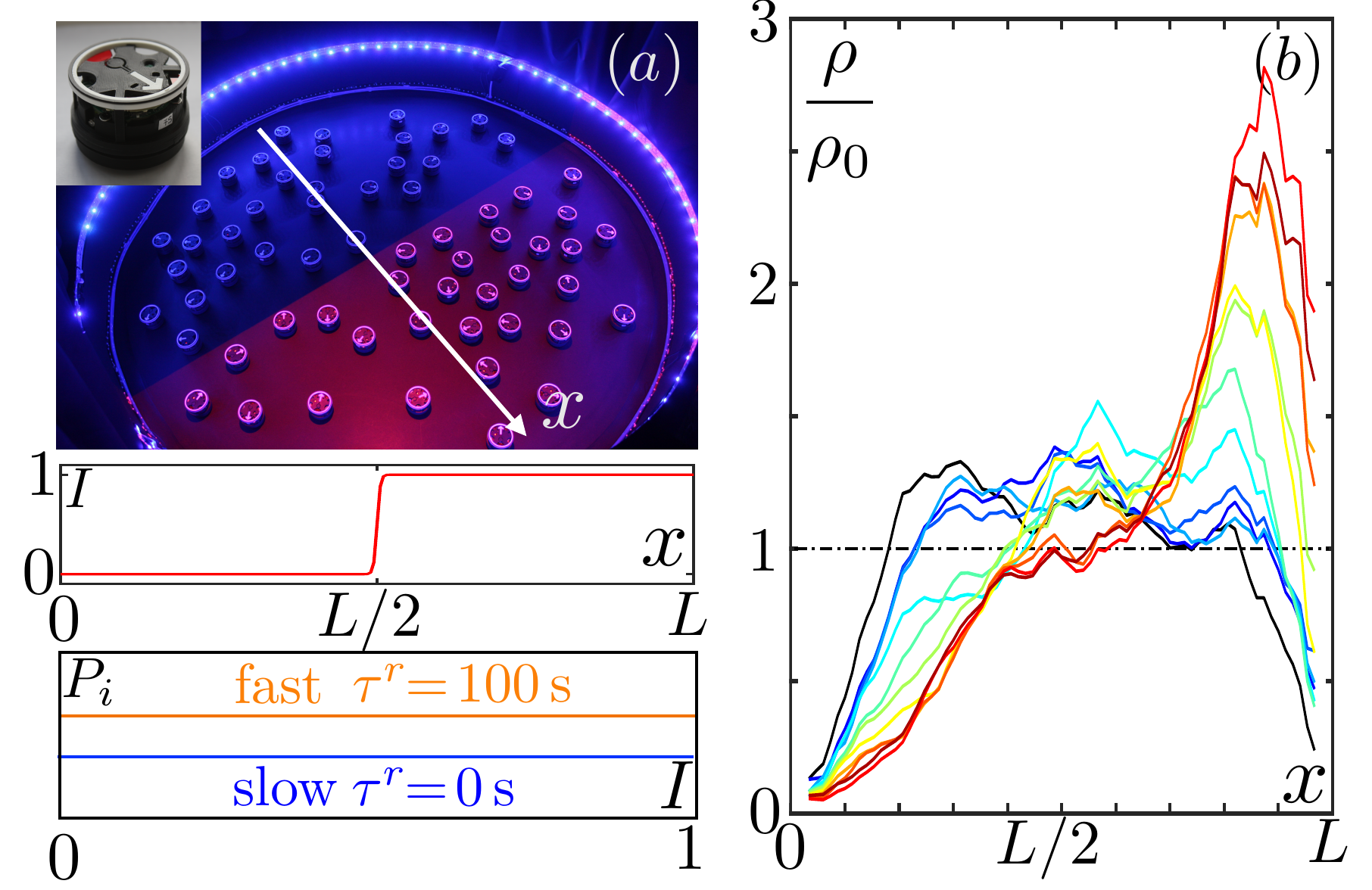}
\vspace{-0mm}
\caption{Swarm robotics experiment : (a) $N\!=\!64$ robots~\cite{loi2025pogobot} explore a circular arena, half of which in the light, the other half in the dark. The motility policy of each robot is initially picked at random between fast and slow and is insensitive to the light. (b) Density profiles aggregated over 6 realisations (black: without communication; from blue to red: with communication, 10 time steps separated by $120\,\mathrm{s}$). }
\label{fig:exp}
\vspace{-5mm}
\end{figure}
We illustrate the robustness of the phenomenon by reproducing it in swarm robotics experiments (Fig.~\ref{fig:exp}) and simulations of both repulsive active Brownian particles (ABP) and point-like Brownian particles (BP) (Fig.~\ref{fig:num}). A recently developed kinetic theory~\cite{jung2025,jung2026,jung2026collective}, together with an analytically tractable hydrodynamic reduction reveal the mechanism underlying this learning-induced interface localization. %Different motilities lead to different exploration lengths, hence to spatial differences in accumulated rewards. Local policy selection turns these differences into a heterogeneous distribution of motilities, generating an effective collective transport response to the external field. The resulting localization can be interpreted as a form of spatial information processing through differential exploration, without individual sensorimotor navigation. More generally, our results demonstrate that collective learning can generate macroscopic environmental responses that are outside the repertoire of individual motion policies \cite{ariosto2026collective}.

We first describe the effect observed in a swarm of $N\!=\!64$ robots of radius $r_0\!=\!2.5\,\mathrm{cm}$~\cite{loi2025pogobot}, exploring a circular arena of radius $r_A\!=\!75\,\mathrm{cm}$, half of which is homogeneously illuminated, the other half being in the dark (Fig~\ref{fig:exp}(a)). Each robot $i$ performs run-and-tumble motion~\cite{tailleur2008statistical}, moving at a nominal speed $v_0\!=\!5\,\mathrm{cm/s}$ during runs of duration $\tau^r_i\!\in\!\{0, 100\}\,\mathrm{s}$, interspersed with tumbles of exponentially distributed duration with mean $\langle\tau^t\rangle\!=\!20\,\mathrm{s}$. The running times $\tau^r_i$ sets the two possible motilities, hence policies, $P_i$, of the robot. Each robot computes a reward $R_i(t)$ as the light intensity accumulated along its trajectory over a memory window $\tau_M\!=\!10\,\mathrm{s}$. The robots are initially uniformly distributed in the arena. During $300\,\mathrm{s}$, they then explore space without communicating, after which, when two robots are within range $r_C\!=\!13\,\mathrm{cm}$, each of them accepts to establish communication with probability $\alpha_C\!=\!10^{-3}$. The robot with a lower reward then adopts both the policy and the reward of its better-performing neighbor. Importantly, the reward does not directly influence the motion of individual robots, which remains entirely independent of the local illumination. Nevertheless one observes on Fig.~\ref{fig:exp}(b) that the robots aggregate, starting on the light side of the light/dark interface, before spreading in the direction of the light region. 
Environmental information has affected the collective dynamics exclusively through the exchange of policies during communication.

Despite careful calibrations of sensors and motors to minimize robot-to-robot variability, the experiment is considerably more complex than the effective dynamics described above (see {Supplemental Material (SM)~\cite{SM}}). While this may demonstrate the robustness of the effect, it leaves open the possibility of implementation-specific artifacts. We thus turn to numerical simulations of repulsive ABP, accessing a continuum of policies, and point-like BP, with two policies. 
\begin{figure}[t!]
 \centering
 \includegraphics[width=0.95\linewidth]{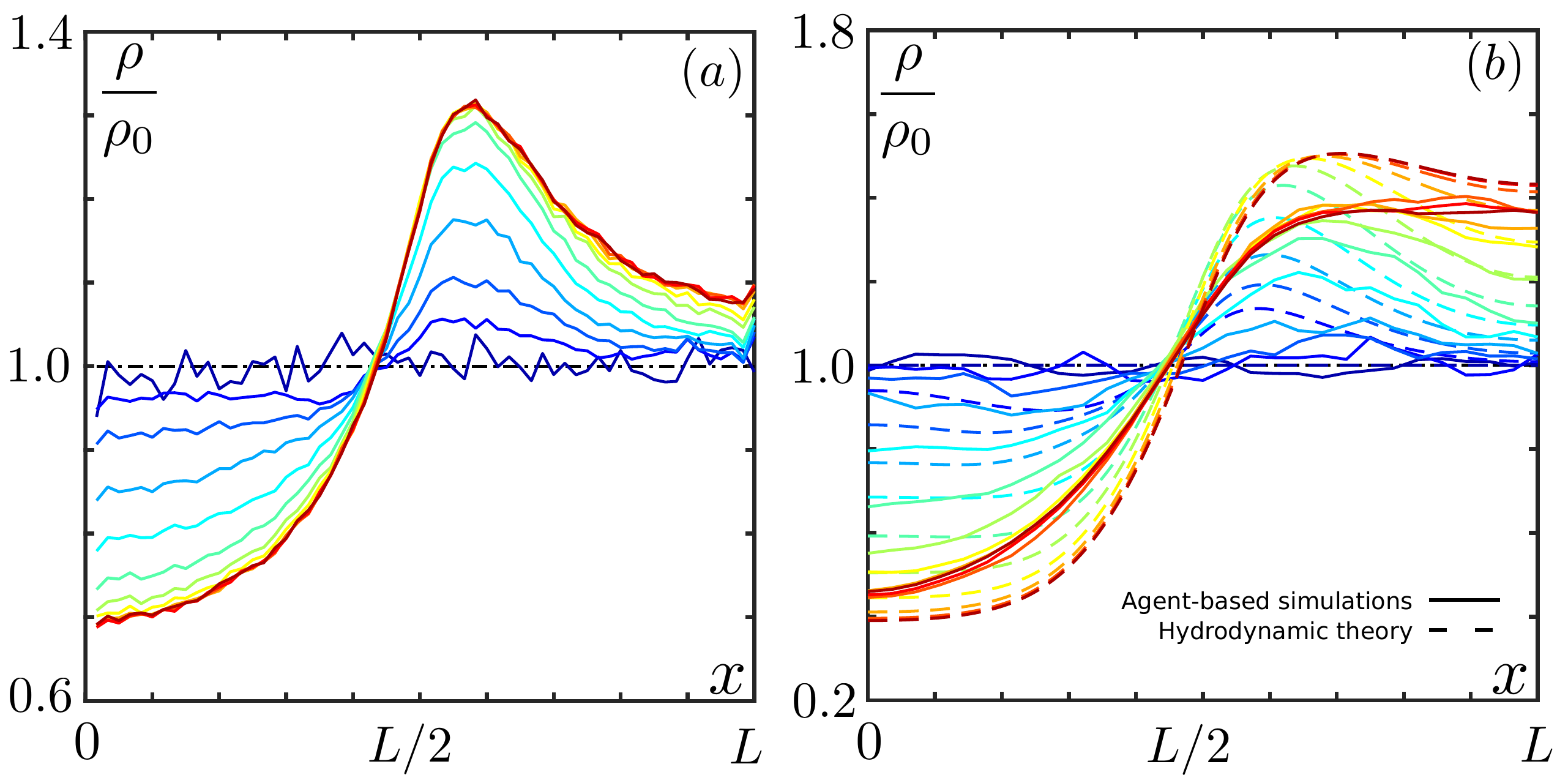}
 \caption{Numerical simulations of collective learning for $N=900$ agents: density profiles aggregated over $50$ realizations for (a) repulsive ABP with a continuum set of policies (active speeds) and (b) point-like BP with two possible policies (diffusion constant); continuous line: agent-based simulations; dashed lines: numerical integration of equations~(\ref{eq:densities}). Learning parameters $\tau_M = 100$, $D_P = \lambda_P = 10^{-3}$, $\alpha_T=1$. (Same color code as Fig.~\ref{fig:exp}).}
 \label{fig:num}
 \vspace{-5mm}
\end{figure}
The ABPs interact through a pairwise WCA potential~\cite{weeks1971role}, with radius $\sigma=1$, fixing the unit of length. The policies of the ABPs are set by their active speeds $P_i\!=\!v_{0,i}\in (0,v_{0,\text{max}})$, with $v_{0,\text{max}}=1$ setting the time unit. Their angular diffusion has amplitude $D_\theta=0.5$.  In the absence of communication, the rewards and policies obey: 
{
\setlength{\abovedisplayskip}{3pt}
\setlength{\belowdisplayskip}{5pt}
\bea
\dot{R}_i &=& \tau_M^{-1}(I(r_i)-R_i), \label{eq:rew}\\
\dot{P}_i &=& \sqrt{2D_P}\,\eta_P. \label{eq:pol}
\eea
}
where $r_i$ is the current position of agent $i$. One recognizes in Eq.~(\ref{eq:rew}) the temporal integration of the local light intensity to compute the reward.
Eq.~(\ref{eq:pol}) encodes the mutation process through a diffusion of amplitude $D_P$ in policy space, with $\eta_P$ a Gaussian white noise. The policies remain bounded in $(0,1)$ by imposing reflecting boundary conditions. Communication is implemented as follows: at each time step, each agent copies the reward and policy of the best of its neighbors, located within a radius $r_C=2^{1/6}$. When the two rewards are equal, the copy happens toward one of the two agents with equal probability $p=1/2$.

The Brownian particles, to be considered as the diffusive limit of motile particles (and not as thermal particles), perform simple diffusion. Their two possible policies are set by their diffusion constant $P_i\!=\!D_i\!\in\,\{D_s\!=\!0.1, D_f\!=\!1.0\}$. Space and time units are identical to the ABP simulations, thus yielding the magnitude of the diffusion coefficients $D_f = v^2_\text{max}/2 D_\theta$. The reward is integrated as above, while the communication is set following the same rules as in~\cite{jung2026}: with rate $\lambda_T$, a pair of agents $i$ and $j$ is drawn randomly from the list of all possible pairs in a range of interaction $r_C=1.0$. Agent $i$ becomes the teacher and agent $j$ the student with a probability 
$p_T(R_i,R_j) = \frac{1}{2}\left( 1+ \tanh\big[\alpha_T \big(R_i - R_j \big)\big] \right)$.
The effective rate of teaching events for an agent $i$ is therefore $\lambda_T$ times the number of its neighbors.  Additionally we add a mutation rate $\lambda_P$ with which agents randomly swap between the two policies.

In both cases the simulations are conducted in two dimensions with periodic boundary conditions in a box of size $2L \times L_y$, with $L=30, L_y=150$. The light zone is a slab of width $L$ extending from $L/2$ to $3L/2$, with light intensity $I=1$ surrounded by a dark zone where $I=0$. Particles are initially distributed randomly in the arena, with random initial rewards and policies. The system first evolves without communicating, until the rewards `equilibrate'; then communication is switched on. Figures of simulation results display only half of the computational domain, $x\!\in\![0,L]$.  See SM \cite{SM} for the specific values of the dynamical parameters. 
Figure~\ref{fig:num} demonstrates that in both cases, irrespectively of the important differences between the two models -- ABP vs.~BP, repulsive vs.~point-like, continuous vs.~binary policies -- the same localization on the light side of the light/dark interface takes place, eventually followed by a spreading towards the light area.

\begin{figure}[t!]
    \centering
    \includegraphics[width=0.95\linewidth]{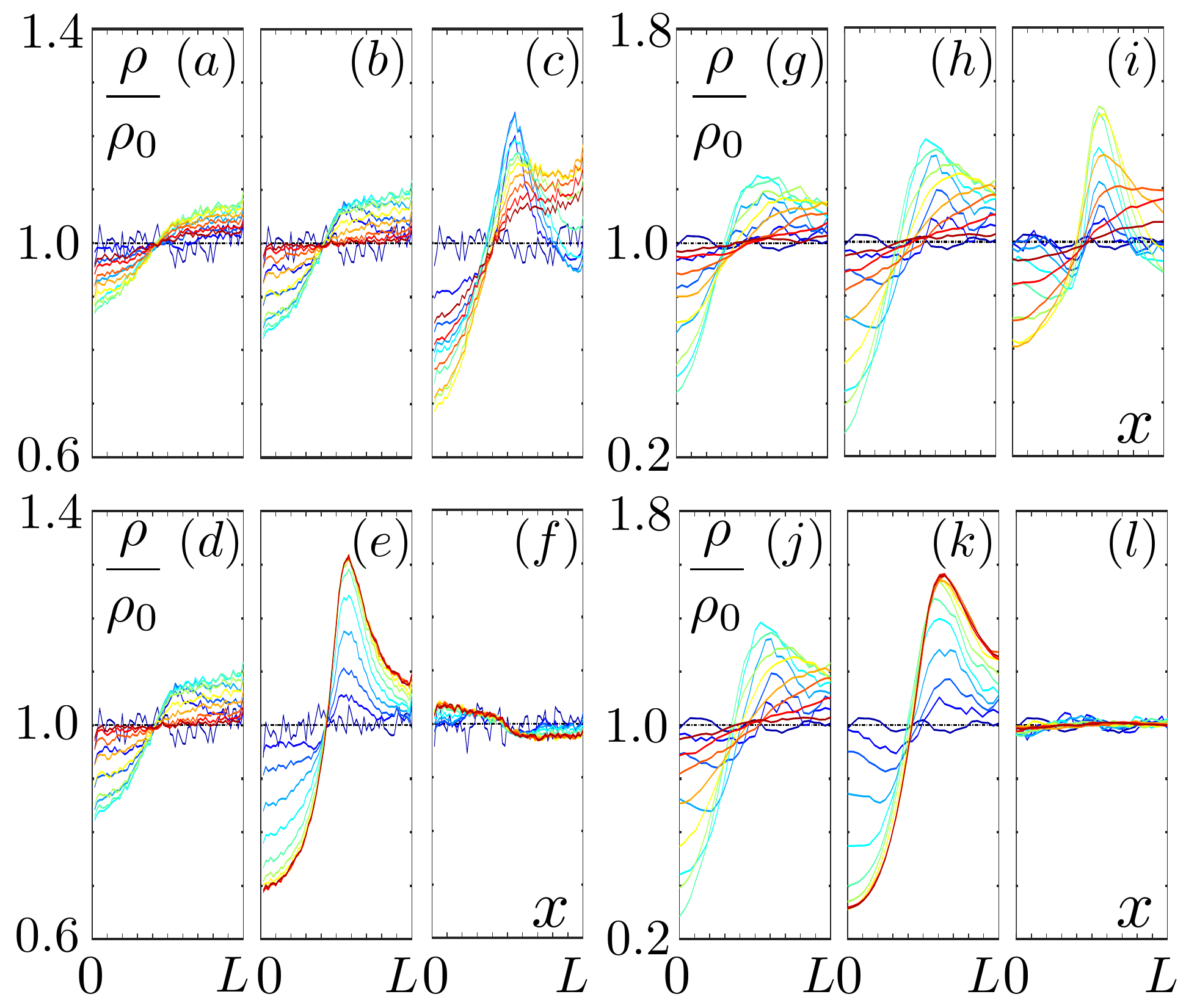}
    \caption{Evolution of the density profiles for two sets of learning parameters for both ABP (a-f) and BP (g-l) agent-based simulations: Top row, (a,b,c) and (g,h,i) $\tau_M = 10^4, 10^2, 1$, no mutation ($D_P=\lambda_P=0$). Bottom row, (d,e,f) and (j,k,l), $D_P=\lambda_P=0, 10^{-3}, 10^{-1}$, $\tau_M = 100$; $\alpha_t=100$. Other parameter values are explored in SM \cite{SM}.}
    \label{fig:params}
    \vspace{-2mm}
\end{figure}

We further examine the role of two key parameters of the learning process: $\tau_M$, the integration time used to compute the reward and the mutation rates $D_P$ and $\lambda_P$ for ABP and BP, respectively. The top row of Fig.~\ref{fig:params} displays the density profiles obtained in the absence of mutation, for decreasing $\tau_M\!=\!10^4, 10^2, 1$: in both models the smaller $\tau_M$, the stronger the localization, pointing at  a possible role of the diffusive length $\xi\!=\!\sqrt{D_{\rm eff} \tau_M}$, where $D_{\rm eff}$ is the effective diffusion constant of the agents. 
One also notes that the localization is maximum at intermediate times, and then vanishes on long time. In the absence of mutation, the transfer of policies during the learning process eventually leads to the fixation of one policy leaving a population with zero diversity. From there on, the learning dynamics stops and the density gradients vanish.
The second row of Fig.~\ref{fig:params} further stresses the role of mutations in the case $\tau_M\!=\!100$. For both models, the left panel displays the dynamics of the density profile in the absence of mutation, where the transient localization is observed. The right panel demonstrates that a too large mutation rate is detrimental, no learning can take place, and the localization does not emerge. In between there is a range of moderate mutation rate, for which a non-equilibrium steady state with localization is maintained. 
In the experiments there are no mutation and we could indeed observe the fixation of the policy before the end of some  experimental runs. The time scale for the homogenization of the density is by far too long to be captured within the life time of the batteries. However we observe the transient nature of the localization in the evolution of the local difference of rewards (see below and SM \cite{SM}).

We now take advantage of the simplicity of the BP model to derive the evolution equations for the density of fast and slow agents following the kinetic theory scheme introduced in~\cite{jung2025}. The starting point is the evolution equation for the single-particle phase-space density $f_m(R,x,t)$ of a particle being at position $x$, at time $t$, with motility $m$, fast ($f$) or slow ($s$), and reward $R$:
\beq
\partial_t f_m(R,x,t) = I_{\mathrm{diff}}+I_{\mathrm{reward}}+I_{\mathrm{learn}}+I_{\mathrm{mut}},
\eeq
where (${\bar m}$ being the complementary policy of $m$)
{\small
\begin{align}
&I_{\mathrm{diff}}+I_{\mathrm{reward}} = D_m\Delta f_m - \tau_M^{-1}\partial_R \big((I(x)-R) f_m\big)\\
&I_{\mathrm{learn}} \! = 2\lambda_T f_m\!\int\!\!dR'\tanh\bigl(\alpha_T(R-R')\bigr)\!\!\!\!\!\!\sum_{m'\in\{s,f\}}\!\!\!\!\!\!f_{m'}(R'\!,x,t) \\
&I_{\mathrm{mut}} \!= \lambda_{P}(f_{\bar m}-f_m).
\end{align}}
Introducing the density of slow and fast agents ($m\!=\!s,f$) $\rho_m(x,t)\!=\!\int\!dR f_m(R,x,t)$, as well as their average reward $\mu_m(x,t)\!=\!\rho_m^{-1}\int\!dR\,R f_m(R,x,t)$ and variance $\sigma_m^2(x,t)\!=\!\rho_m^{-1}\int\!dR\,(R-\bar{R}_m(x,t))^2 f_m(R,x,t)$, expanding $\tanh(\alpha_T(R-R'))=\alpha_T(R-R')+\mathcal O(\alpha_T^3)$, one finds: 
\beq
\partial_t\rho_m\!=\!D_m\partial^2_{xx}\rho_m\!+\!\lL\rho_m\rho_{\mbar}(\mu_m\!-\!\mu_{\mbar})\!+\!\lambda_P(\rho_{\mbar}\!-\!\rho_m),
 \label{eq:densities}
\eeq
where $\lL=2\lambda_T\alpha_T$. In the r.h.s.~of Eq.~(\ref{eq:densities}), the first term describes spatial diffusion, the second term is the teaching contribution, and the last term corresponds to mutations.
These equations are closed by the evolution equations for $\mu_m$ and $\sigma_m^2$ provided in the End Matter (EM) section. Solving this closed set of hydrodynamics equations, we obtain the density profiles provided in dashed lines on the right panel of Fig.~\ref{fig:num}. They very well match the profiles obtained from the agent based simulations (see also SM \cite{SM}, where it is shown that the dependencies on the learning parameters are also well captured).

While the six coupled hydrodynamic equations look rather involved, one can identify a few important elements. Aside from diffusion and mutation, Eq.~(\ref{eq:densities}) contains a teaching term proportional to $\lL$. This term is nonzero only when both fast and slow agents are locally present, reflecting a fundamental property of natural selection: selection among policies ceases once all agents share the same policy. This teaching term is also proportional to a `source' %$S(x,t) = \mu_m(x,t)\!-\!\mu_{\mbar}(x,t)$, 
$S(x,t) = \mu_s(x,t)\!-\!\mu_f(x,t)$,
the difference between the local average rewards. Recalling that none of the two policies has an intrinsic advantage over the other, the local reward difference must originate from the different rates at which the two populations transport their reward. Since the learning term conserves the local agent density and only changes the relative proportions of fast and slow agents, only the coupling between the learning-induced redistribution of policies and their different motilities can ultimately generate spatial heterogeneities. In the following, we simplify the hydrodynamic equations to put this intuition on firm grounds.

Introducing the density field $\rho=\rho_f+\rho_s$ and the auxiliary field $\psi=\rho_f-\rho_s$, one finds from Eq.~(\ref{eq:densities}):
\begin{align}
\partial_t\rho&\!=\!\Db\partial^2_{xx}\rho\!+\!D_0 \partial^2_{xx}\psi, \label{eq:rho}\\
\partial_t\psi&\!=\!D_0\partial^2_{xx}\rho\!+\!\Db \partial^2_{xx}\psi\!-\!\frac{\lT}{2}(\rho^2\!-\!\psi^2)S-2\lambda_{P}\psi, \label{eq:psi}
\end{align}
with $\Db=(D_f+D_s)/2$ and $D_0=(D_f-D_s)/2>0$. 
We first analyze these evolution equations assuming that the source term $S(x,t)$ is given, in which case Eqs.~(\ref{eq:rho},\ref{eq:psi}) are closed. The density $\rho(x,t)$ being the only conserved field, and assuming that the source varies slowly in time, we eliminate adiabatically the field $\psi(x,t)$ to obtain a conservation equation for $\rho(x,t)$ in the form
\beq
\partial_t\rho\!=\!-\partial_x J \quad \text{with} \quad  J=-\partial_x \left[(\Db+D_0 w)\rho\right], \label{eq:cons}
\eeq
with $w\equiv \psi/\rho$ and where $\psi$ is evaluated as the stationary solution of Eq.~(\ref{eq:psi}), expressing $\rho$ from the zero-flux solution of Eq.~(\ref{eq:cons}),
$\rho(x)=A/\big(\Db+D_0 w(x)\big)$, with $A$ a normalization constant.
The resulting picture is that of particles diffusing with an effective diffusivity $D_{\textrm{eff}}(x)=\big(\Db+D_0 w(x)\big)$, which corresponds to the average diffusivity of a population of agents with fractions $(1+w)/2$ of fast agents and $(1-w)/2$ of slow agents.

For a source term which varies slowly in space, one can further neglect the space derivative of $\psi$ in Eq.~(\ref{eq:psi}) to find $w=-f(\kappa \rho S)$ with $\kappa=\lL/(2\lambda_{P})$ and $f(u)=u/(1+\sqrt{1+u^2})$. The steady-state density profile then reads to leading order in S (see SM \cite{SM}):
\beq
\rho(x)=\rho_0 \left[1+\frac{D_0 \kappa \rho_0}{2\Db}S(x)+\mathcal O(S^2)\right], \label{eq:rhoS}
\eeq
establishing a remarkably simple proportionality relation between the density perturbation $\delta\rho=\rho-\rho_0$ over the homogeneous profile $\rho_0$ and the source $S(x)$, with a positive proportionality coefficient.
\begin{figure}[t!]
    \centering
    \includegraphics[width=0.95\linewidth]{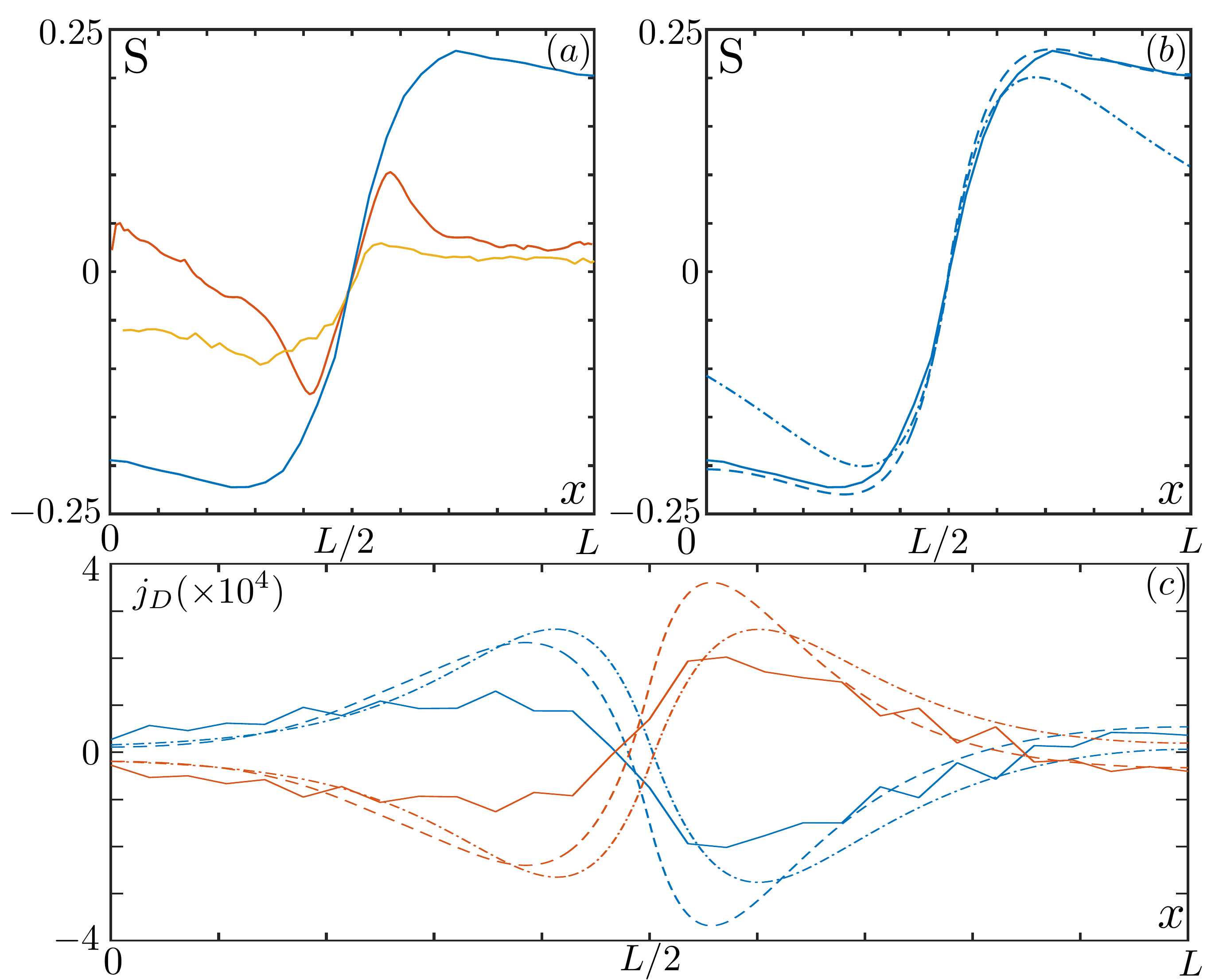}
    \caption{Localization mechanism: Before communication is initiated: the source term (a) in robots experiments (red), ABP (orange) and BP (blue) simulations; (b) in BP agent based simulations (continuous line), integrating Eq.~(\ref{eq:densities}) together with their closure equations (dashed), and as given by Eq.~(\ref{eq:source}) (dash-dotted). In the steady state: (c) the diffusive (blue) and the teaching plus mutation (red) contribution to the density dynamics of the slow agents in Eq.~(\ref{eq:densities}) (same line code as in (b)).}
    \label{fig:deltaR}
    \vspace{-2mm}
\end{figure}

As a second step, we determine $S(x)$ from the dynamics of the first and second moments of $R$. To keep the problem analytically tractable, we use a simplified equations for the mean reward (see EM for the full equations):
%
%\begin{align}
\begin{equation}
\partial_t\mu_m = D_m\partial^2_{xx}\mu_m+\tau_M^{-1} (I(x)-\mu_m), %+ \lL\rho\sigma_m^2, 
\label{eq:reward} %\\
%\partial_t\sigma_m^2 &= D_m\partial^2_{xx}\sigma_m^2+2D_m(\partial_x\mu_m)^2 - 2\tau_M^{-1}\sigma_m^2 
%\label{eq:variance}
\end{equation}
%\end{align}
%
where we have neglected the feedback of the learning process on the reward dynamics, therefore decoupling the mean $\mu_m$ from the variance $\sigma_m^2$.
Over time scales larger than $\tau_M$, we can use the adiabatic approximation $\partial_t\mu_m \approx0$ in Eq.~(\ref{eq:reward}). Solving the resulting differential equation using Green functions $G_{s,f}(x)$ for slow and fast agents, we obtain the following simple form (see SM \cite{SM}):
\beq
S=(G_{s}-G_{f})\conv I   \label{eq:source}
\eeq
with $G_{m}(x)=\frac{1}{2\xi_m}e^{-|x|/\xi_m}$ and $\xi_m = \sqrt{D_m\tau_M}$.

Figure~\ref{fig:deltaR}(a) displays the source term before the learning has started, actually measured in the swarm robotics experiments and the two agent-based simulations. In all cases, one observes a characteristic shape with a negative, respectively positive, contribution on the dark, respectively light, side of the interface. Figure~\ref{fig:deltaR}(b) shows that the source term is well captured by the kinetic equations [Eq.~(\ref{eq:densities})], but also by the reduced hydrodynamics description [Eq.~(\ref{eq:source})]. Figure~\ref{fig:deltaR}(c) displays the diffusive and the teaching plus mutation contribution to the density evolution of the slow agents. On the light side slow particles are diffusing away because their density is high. This is compensated by the fluxes of fast particles diffusing towards the peak that are turned slow by teaching. The presence of these fluxes clearly demonstrate the nonequilibrium nature of the localized steady state.

The above analysis provides a direct interpretation of the mechanism underlying the collective learning-induced localization. First, at this level of approximation, stationary density heterogeneities are proportional to the local difference in average reward between slow and fast agents [Eq.~(\ref{eq:rhoS})]. Second, this reward difference results from the unequal spatial transport of reward by the two populations. Mathematically, it amounts to applying a differential spatial filter to the illumination profile, suppressing its uniform component and emphasizing spatial variations, particularly near interfaces [Eq.~(\ref{eq:source})].

Altogether, collective learning therefore converts differences in exploration timescales into spatially selective population changes, which, through differential diffusion, generate density heterogeneities. Remarkably, this mechanism produces a response to spatial variations of illumination even though neither policy involves any sensorimotor coupling. In this sense, the collective learning dynamics effectively endow the population with a spatial sensing capability that is entirely absent at the individual level.
Interestingly, the learning process leads to a stationary state maintained by a continuous teaching, which acts similarly to an external drive, in the sense that the system goes back to a trivial homogeneous state when teaching is switched off. Learning thus differs here from the process of finding an optimal state (often pictured as a maximum in a reward landscape), in which the system then stays forever even without teaching.

Our results resonate with recent findings in bacterial biofilms, where spatial organization of distinct phenotypes emerges from stochastic switching and environment-dependent selection, without requiring individual phenotypic responses to local conditions~\cite{mookherjee2023phenotypic}. However, there are interesting differences to be underlined. In biofilms, selection operates through differential reproduction, with growth rates determined by the local environment. Here, selection is driven by reward differences emerging from differential exploration. Rather than amplifying a pre-existing, environment-dependent fitness, collective learning generates an effective, spatially varying, fitness landscape through the transport of environmental information. This redistributes motility policies and produces spatial localization, revealing a distinct mechanism for collective environmental response beyond individual response capabilities.

This work was supported by the Agence Nationale pour la Recherche under Grant No ANR-24-CE33-7791, and by the Austrian Science Fund (FWF) 10.55776/PAT1139125 (GJ).
\vspace{-5mm}

\bibliography{references}
\vspace{3mm}
\emph{End Matter} – We provide here the complementary evolution equation for the mean reward and the reward dispersion:
{\small
\begin{align}
\partial_t\mu_m(x,t) &= D_m\partial^2_{xx}\mu_m+\frac{2D_m}{\rho_m}(\partial_x\mu_m)(\partial_x\rho_m) +\tau_M^{-1} (I(x)-\mu_m) \nonumber \\
& +\lL\sigma_m^2\rho +\lambda_P \frac{\rho_{\mbar}}{\rho_m}(\mu_{\mbar}-\mu_m), \label{eq:memory}\\
\partial_t\sigma_m^2(x,t) &= D_m\partial^2_{xx}\sigma_m^2+\frac{2D_m}{\rho_m}(\partial_x\sigma_m^2)(\partial_x\rho_m) +2D_m(\partial_x\mu_m)^2 \nonumber \\
 &- 2\tau_M^{-1}\sigma_m^2 + 2\lL\sigma_m^4\rho \frac{1-2\mu_m}{\mu_m(1-\mu_m)+\sigma_m^2} \nonumber \\
 &+\lambda_P \frac{\rho_{\mbar}}{\rho_m}  \left((\mu_m-\mu_{\mbar})^2+\sigma_{\mbar}^2-\sigma_m^2\right).
\label{eq:variance}
\end{align}
}
with $\lL=2\lambda_T\alpha_T$ and agent density $\rho(x,t)=\rho_f(x,t)+\rho_s(x,t)$.
The derivation is based on the general theoretical framework developed in \cite{jung2025,jung2026}, assuming that $f_m(R,x,t)$ is given by a $\beta$-distribution in $R$, which is a convenient parametrization of the distribution for a bounded random variable ($0 \le R \le 1$).

\end{document}